\documentclass[11pt,a4paper]{article}

\usepackage[margin=1in]{geometry}
\usepackage[utf8]{inputenc}
\usepackage[T1]{fontenc}
\usepackage{lmodern}
\usepackage[authoryear]{natbib}
\usepackage[colorlinks=true,citecolor=blue,urlcolor=blue,linkcolor=blue]{hyperref}
\usepackage{graphicx}
\usepackage{amsmath,amssymb,amsthm}
\usepackage{mathtools}
\usepackage{bm}
\usepackage{booktabs}
\usepackage{enumitem}
\usepackage{xurl}
\newtheorem{theorem}{Theorem}[section]
\newtheorem{proposition}[theorem]{Proposition}

\newtheorem{corollary}[theorem]{Corollary}
\newtheorem{definition}[theorem]{Definition}
\newtheorem{assumption}[theorem]{Assumption}
\newtheorem{remark}[theorem]{Remark}

\newcommand{\R}{\mathbb{R}}

\newcommand{\E}{\mathbb{E}}
\newcommand{\Var}{\mathrm{Var}}
\newcommand{\Prob}{\mathbb{P}}
\newcommand{\op}{\mathrm{op}}

\newcommand{\diag}{\mathrm{diag}}

\newcommand{\KL}{\mathrm{KL}}
\newcommand{\strictLower}{\mathrm{strictLower}}
\newcommand{\F}{\mathcal{F}}

\title{\textbf{Sequential Stopping Rules for LLM Reasoning}}

\author{
Terence D.~Agbeyegbe\thanks{Department of Economics, Hunter College and Graduate Center, CUNY. Email: \href{mailto:tagbeyeg@hunter.cuny.edu}{\texttt{tagbeyeg@hunter.cuny.edu}}}
\and
Toneukarin G.~Agbeyegbe\thanks{Department of Statistics, Rutgers University. Email: \href{mailto:tga17@scarletmail.rutgers.edu}{\texttt{tga17@scarletmail.rutgers.edu}}}
}

\date{}

\begin{document}

\maketitle

\begin{abstract}
Long-context reasoning in large language models (LLMs) is sequential evidence accumulation: each added sample, token, or step contributes information, and when computation is costly, deciding when to stop is a statistical problem. Existing heuristics (fixed budgets, confidence thresholds, entropy-based early exit) lack formal guarantees. We develop a framework grounded in classical sequential analysis, testing whether accumulated evidence has positive drift, with Type~I error controlled at any data-dependent stopping time via Ville's inequality. We study two test supermartingales: a Beta-mixture e-process, with an $O(\sqrt{n\log n})$ boundary, and a Robbins-stitched betting e-process, attaining the law-of-the-iterated-logarithm \emph{rate} $O(\sqrt{n\log\log n})$. Both give exact finite-sample control; the latter is \emph{rate}-optimal (not constant-optimal), the lower bound imported from \citet{wald1945sequential}, \citet{farrell1964}, and \citet{lai1976confidence}. We instantiate two settings: self-consistency certification (an i.i.d.\ $\pm1$ vote process) and a \emph{cross-context} content-sensitivity certificate for PaTH attention (a per-input certificate is precluded by within-context dependence and left open). Simulations of the actual constructions confirm validity; the cross-context PaTH certificate controls Type~I with power $0.994$; and on $60$ GSM8K problems the method certifies $59/60$, including one \emph{incorrect} plurality, since self-consistency certifies the mode, not correctness. The finite-sample efficiency gap is small and sign-varying, favouring the simpler Beta-mixture.


\end{abstract}

\section{Introduction}
\label{sec:introduction}

The deployment of large language models (LLMs) in reasoning tasks has revealed a tension between reliability and computational cost. Test-time scaling (sampling multiple responses, extending context windows, running additional reasoning steps), improves output quality but consumes resources \citep{snell2024scaling}. The question of \emph{when to stop} is thus both statistical (is there sufficient evidence for the conclusion?) and economic (is further computation worth the cost?).

\subsection{The Problem}

Consider three settings where this tension arises.

\paragraph{Self-consistency.} When an LLM is queried multiple times at positive temperature, consistency across responses provides evidence about the model's terminal output distribution. The self-consistency method \citep{wang2023selfconsistency} selects the majority response, but typically fixes the sample size. How many samples suffice to \emph{certify} that the majority (plurality) response is genuinely the mode of the output distribution?

\paragraph{Long-context reasoning.} Transformer-based models process sequences by accumulating information across positions. Position encodings, such as RoPE \citep{su2024roformer} and PaTH \citep{yang2025path}, determine how this accumulation occurs. When does the accumulated context provide a sufficient signal for the task at hand?

\paragraph{Chain-of-thought.} Multi-step reasoning decomposes problems into intermediate steps. Each step contributes evidence toward the final answer. When has enough reasoning occurred to justify confidence in the conclusion?

In each setting, the structure is \emph{sequential evidence accumulation}: a process $(S_n)_{n \geq 1}$ where $S_n$ represents cumulative evidence at stage $n$, and the decision-maker must determine when $S_n$ is large enough to warrant stopping.

\begin{remark}[Scope of the i.i.d.\ theory]
\label{rem:scope}
Our formal guarantees apply directly to \emph{self-consistency}, where responses are conditionally i.i.d.\ given the prompt, and to the PaTH \emph{ensemble} of Section~\ref{sec:path}, where we specify the randomizing measure explicitly. For long-context and chain-of-thought reasoning, increments are serially dependent and the drift is generally non-stationary; we treat these as motivating examples and flag in Section~\ref{sec:model} exactly which assumptions would be required to cover them.
\end{remark}

\subsection{The Gap}

Existing approaches to stopping are largely heuristic: \emph{fixed budgets} (a predetermined number of samples/tokens), \emph{confidence thresholds} (stop when reported confidence exceeds a threshold, despite known miscalibration), and \emph{entropy-based early exit} \citep{schuster2022confident}. These may work well on average but provide no error control; they can stop too early when signal is weak, or waste computation when signal is strong.

The statistical literature offers an alternative: \emph{sequential hypothesis testing}. Beginning with \citet{wald1945sequential} and refined by \citet{robbins1970statistical}, \citet{farrell1964}, and \citet{lai1976confidence}, this theory provides stopping rules with exact, finite-sample error control. The key insight is that specific stochastic processes, \emph{test supermartingales}, satisfy Ville's inequality, enabling valid inference at arbitrary, data-dependent stopping times \citep{howard2021timeuniform,ramdas2023gametheoretic}.

\subsection{Contributions}

\begin{enumerate}[nosep]
    \item \textbf{A unified framework} (Section~\ref{sec:model}). We formalize evidence accumulation, defining the evidence process, hypotheses, loss structure, and assumptions, and we state precisely which applications the assumptions cover (Remark~\ref{rem:scope}).
    \item \textbf{Two stopping rules with provable guarantees} (Section~\ref{sec:stopping_rules}). We construct a Beta-mixture and a Robbins-stitched (betting) e-process, both giving exact Type~I control via Ville's inequality. The Beta-mixture instantiates the Martingale Majority Certificate of \citet{cordero2025certified}, while the stitched process adapts the hedged-capital betting martingale of \citet{waudbysmith2024estimating} over geometric scales in the manner of \citet{howard2021timeuniform}.
    \item \textbf{Theoretical analysis} (Section~\ref{sec:theory}). We prove validity, derive stopping-time bounds under the alternative, and characterize regret against a \emph{valid} oracle (the true SPRT). We show the stitched construction is \emph{rate}-optimal and ground the matching lower bound in \citet{farrell1964} and \citet{lai1976confidence}, without claiming constant-optimality.
    \item \textbf{A well-posed cross-context PaTH certificate} (Section~\ref{sec:path}). We give an explicit null ensemble over contexts and a non-telescoping evidence process, prove and \emph{run} a valid cross-context certificate (Type~I $0.000$, power $0.994$), show why a per-input certificate is precluded by within-context dependence, and establish the low-rank/drift link under an operator-norm condition on the coupling matrix.
    \item \textbf{Finite-sample evaluation on exact constructions} (Sections~\ref{sec:path}--\ref{sec:discussion}). Our experiments simulate the \emph{actual} $\pm1$ and stitched constructions alongside an empirical LLM study. Validity holds; the efficiency advantage of the stitched construction is small and sign-varying at practical $n$, and we explain the finite-sample reversal.
\end{enumerate}

\subsection{Related Work}

\paragraph{Sequential analysis.} \citet{wald1945sequential} introduced the sequential probability ratio test (SPRT); \citet{wald1948optimum} established its optimality for simple hypotheses. \citet{robbins1970statistical} connected sequential testing to the Law of the Iterated Logarithm. \citet{farrell1964} established the $\log\log$ lower bound on expected sample size as the effect size vanishes, and \citet{lai1976confidence} and \citet{lorden1970} refined the theory. \citet{howard2021timeuniform} unified these via ``stitching''; \citet{ramdas2023gametheoretic} survey anytime-valid inference.

\paragraph{Test supermartingales, e-values, and betting.} \citet{ville1939etude} proved the inequality underlying our validity guarantees. \citet{shafer2011test} developed the betting interpretation; \citet{grunwald2024safe} systematizes e-values; \citet{waudbysmith2024estimating} develop the hedged-capital betting process our stitched construction uses; \citet{kaufmann2021mixture} study mixture martingales; \citet{balsubramani2016sequential} build sequential tests attaining the finite-LIL rate.

\paragraph{Self-consistency in LLMs.} \citet{wang2023selfconsistency} introduced self-consistency. \citet{cordero2025certified} formalized certification via the Martingale Majority Certificate, which our Beta-mixture instantiates; we emphasize (following them) that this certifies the \emph{mode} of the output distribution, not correctness.

\paragraph{Adaptive computation and position encoding.} \citet{graves2016adaptive} and \citet{dehghani2019universal} introduced adaptive computation; \citet{schuster2022confident} early-exit for language models; \citet{snell2024scaling} study compute-optimal test-time scaling. \citet{vaswani2017attention}, \citet{su2024roformer}, and \citet{yang2025path} developed position encoding; \citet{merrill2023parallelism} and \citet{chen2024circuit} study transformer expressivity.

\subsection{Outline}

Section~\ref{sec:background} reviews sequential testing, Ville's inequality, and the LIL (including the martingale case). Section~\ref{sec:model} formalizes the model. Section~\ref{sec:stopping_rules} constructs the two stopping rules. Section~\ref{sec:theory} establishes the theoretical guarantees. Section~\ref{sec:path} gives the cross-context PaTH certificate and presents numerical and empirical results. Section~\ref{sec:discussion} discusses implications, limitations, and future work. 

\section{Background}
\label{sec:background}

\subsection{Sequential Testing and Ville's Inequality}

The fundamental challenge of sequential testing is \emph{optional stopping}: if the decision to stop depends on observed data, classical fixed-sample guarantees may fail. Ville's inequality provides the solution.

\begin{definition}[Supermartingale]
\label{def:supermartingale}
A sequence $(M_n)_{n \geq 1}$ adapted to a filtration $(\F_n)$ is a \emph{supermartingale} if $\E[|M_n|]<\infty$ and $\E[M_n \mid \F_{n-1}] \leq M_{n-1}$ for all $n \geq 2$.
\end{definition}

\begin{theorem}[Ville, 1939]
\label{thm:ville}
If $(M_n)_{n \geq 1}$ is a non-negative supermartingale with $\E[M_1] \leq 1$, then for any $c > 0$,
\begin{equation}
\Prob\Big( \sup_{n \geq 1} M_n \geq c \Big) \leq \frac{1}{c}.
\end{equation}
\end{theorem}

Ville's inequality controls the probability that the supremum of the process ever exceeds a threshold, regardless of when, or whether, the process is stopped. This is the key to anytime-valid inference.

\begin{remark}[e-process vs.\ test supermartingale]
\label{rem:eprocess_dist}
Following \citet{ramdas2023gametheoretic}, an \emph{e-process} for a composite null $\mathcal{P}_0$ is a non-negative process $(E_n)$ that is upper-bounded by \emph{some} test supermartingale under \emph{each} $P\in\mathcal{P}_0$; it need not itself be a supermartingale under any single $P$. Both constructions below are in fact test supermartingales under the least-favourable null (Section~\ref{sec:theory}); we use ``e-process'' loosely but flag the distinction where it matters.
\end{remark}

\subsection{The Law of the Iterated Logarithm}

\begin{theorem}[Hartman \& Wintner, 1941; i.i.d.\ case]
\label{thm:lil}
Let $Y_1, Y_2, \ldots$ be i.i.d.\ with mean zero and variance $\sigma^2\in(0,\infty)$. Then
\begin{equation}
\limsup_{n \to \infty} \frac{\sum_{t=1}^n Y_t}{\sqrt{2\sigma^2 n \log \log n}} = 1 \quad \text{almost surely}.
\end{equation}
\end{theorem}

\begin{theorem}[Stout, 1970; martingale case]
\label{thm:mglil}
Let $(Y_t)$ be a martingale-difference sequence adapted to $(\F_t)$ with conditional variances $v_t:=\E[Y_t^2\mid\F_{t-1}]$ satisfying $V_n:=\sum_{t\le n}v_t\to\infty$ a.s.\ and a Lindeberg-type condition. Then, with $S_n=\sum_{t\le n}Y_t$,
\[
\limsup_{n\to\infty}\frac{S_n}{\sqrt{2V_n\log\log V_n}}=1\quad\text{a.s.}
\]
\end{theorem}

\begin{remark}[Why the martingale LIL is needed, and the role of the constant]
\label{rem:lil_care}
Our model (Section~\ref{sec:model}) allows \emph{adapted} increments, not i.i.d.\ ones, so the relevant statement is Theorem~\ref{thm:mglil}, which requires the extra conditions above. Moreover, a sub-Gaussian \emph{upper} bound on the increments (Assumption~\ref{assump:subgaussian}) controls only $\limsup S_n/\sqrt{2\sigma^2 n\log\log n}\le 1$; the matching lower constant ($=1$) additionally requires a lower bound on the conditional variance. We therefore state boundary results in terms of the variance $\sigma^2$ and are explicit that the sub-Gaussian parameter is an upper bound on it.
\end{remark}

\subsection{The Efficiency Gap and What ``Crossed Infinitely Often'' Requires}

The LIL implies that a boundary $b_n=\kappa\sqrt{2\sigma^2 n\log\log n}$ is crossed infinitely often under the null iff $\kappa<1$; for $\kappa>1$ it is crossed only finitely often. Equivalently, any boundary with $b_n/\sqrt{n\log\log n}\to 0$ is crossed infinitely often and yields Type~I error one. Naive constructions (union bounds, Beta-mixtures) yield $b_n\propto\sqrt{n\log n}$; Robbins-style stitching \citep{robbins1970statistical,howard2021timeuniform} achieves the \emph{rate} $\sqrt{n\log\log n}$. We stress ``rate'': attaining the sharp constant $\kappa=1$ requires the grid spacing to shrink ($\eta\downarrow1$), which we do not do (Section~\ref{sec:stopping_rules}).

\subsection{From Wald to Robbins}

\paragraph{Wald's SPRT.} For a simple null $\theta=0$ against a simple alternative $\theta=\theta_1$, the SPRT minimizes expected stopping time among all tests with given error rates \citep{wald1948optimum}. Its boundary is \emph{linear} in $S_n$: one stops when the log-likelihood ratio $(\theta_1/\sigma^2)S_n-(\theta_1^2/2\sigma^2)n$ exceeds $\log(1/\epsilon)$, i.e.\ $S_n\ge \tfrac{\sigma^2\log(1/\epsilon)}{\theta_1}+\tfrac{\theta_1}{2}n$. It requires knowing $\theta_1$.

\paragraph{Robbins' mixture approach.} When $\theta_1$ is unknown, one mixes over alternatives. Smooth priors (e.g.\ Beta) yield the $\sqrt{n\log n}$ rate; mixing over a geometric grid of scales yields the $\sqrt{n\log\log n}$ rate. Our two constructions instantiate these.

\section{Model}
\label{sec:model}

\subsection{The Sequential Evidence Process}

\begin{definition}[Evidence process]
\label{def:evidence_process}
An \emph{evidence process} is a sequence $(S_n)_{n \geq 1}$ adapted to a filtration $(\F_n)_{n \geq 1}$, where $S_n$ represents cumulative evidence at stage $n$, with increments $Y_n:=S_n-S_{n-1}$, $S_0:=0$.
\end{definition}

\begin{center}
\begin{tabular}{lll}
\toprule
Application & Index $n$ & Increment $Y_n$ \\
\midrule
Self-consistency & Number of samples & Vote $\mathbf 1\{X_n=\ell\}-\mathbf 1\{X_n=r\}$ \\
Autoregressive generation & Token position & Cumulative logit confidence \\
PaTH attention (ensemble) & Interval length & Marginal content contribution (Section~\ref{sec:path}) \\
Chain-of-thought & Reasoning steps & Accumulated ``certainty'' (heuristic) \\
\bottomrule
\end{tabular}
\end{center}

\begin{definition}[Bounded increments]
\label{def:increment}
We assume $Y_n$ is $\F_n$-measurable and bounded, $|Y_n|\le B$ a.s.\ for some $B>0$. (For self-consistency, $B=1$; for logit-based settings, $Y_n$ must be explicitly clipped, and $B$ is the clip level.)
\end{definition}

\subsection{Hypotheses and the Decision Problem}

\begin{definition}[Hypotheses]
\label{def:hypotheses}
Let $\theta_n:=\E[Y_n\mid\F_{n-1}]$. We test
$H_0:\ \theta_n\le 0\ \forall n$ versus $H_1:\ \liminf_n\theta_n>0.$
Under Assumption~\ref{assump:stationary} below, $\theta_n\equiv\theta$ and this reduces to $H_0:\theta\le0$ vs.\ $H_1:\theta>0$.
\end{definition}

We write $\ell$ for the current leader response.

\begin{definition}[Stopping and threshold rules]
\label{def:stopping_rule}
A \emph{stopping rule} is a random time $\tau$ with $\{\tau\le n\}\in\F_n$. A \emph{threshold rule} with boundary $(b_n)$ is $\tau_b:=\inf\{n:S_n\ge b_n\}$, deciding $D_{\tau_b}=1$ (reject $H_0$) iff $\tau_b<\infty$.
\end{definition}

\subsection{Loss Structure and the Economic Interpretation of the Cost}

\begin{definition}[Errors and sampling cost]
\label{def:error_loss}
$L_I:=\mathbf 1\{D_\tau=1\}\mathbf 1\{H_0\}$ and $L_{II}:=\mathbf 1\{D_\tau=0\}\mathbf 1\{H_1\}$. The sampling cost is $c\,\tau$ for per-sample cost $c>0$.
\end{definition}

\begin{definition}[Risk]
\label{def:risk}
$R(\tau,D;\theta):=\alpha\,\E_\theta[L_I]+\beta\,\E_\theta[L_{II}]+c\,\E_\theta[\tau].$
\end{definition}

To connect the economic risk $R$ with fixed-level sequential testing, we relate the per-sample cost $c$ directly to the error constraint $\Prob_0(\text{reject})\le\epsilon$.

\begin{proposition}[The cost sets the error level]
\label{prop:cost_maps_eps}
Consider the penalized problem $\min_{\tau}R(\tau,D;\theta)$ over threshold rules of the SPRT form at a reference alternative $\theta_1$, in the small-error regime. The first-order condition equates the marginal reduction in expected error loss from one more sample to its marginal cost, yielding an optimal rejection threshold $1/\epsilon^\star$ with
\begin{equation}
\label{eq:cost_eps}
\epsilon^\star \;=\; \frac{2c\sigma^2}{\alpha\,\theta_1^2},
\qquad\text{equivalently}\qquad
\log(1/\epsilon^\star)\;=\;\log\frac{\alpha\theta_1^2}{2c\sigma^2}.
\end{equation}
Thus the constrained formulation (fix $\epsilon$) and the penalized formulation (fix $c$) are equivalent, with $c\mapsto\epsilon^\star$ given by \eqref{eq:cost_eps}. Proof in Appendix~A.
\end{proposition}

\begin{remark}[Scope of the map]
\label{rem:cost_scope}
This is a reparametrisation at a \emph{reference} alternative $\theta_1$, calibrated on the idealised SPRT (it prices $\Prob_0(\text{reject})\doteq e^{-a}$). The deployed e-processes are materially conservative (Table~\ref{tab:type1}: $0.0385$ at nominal $0.05$), so \eqref{eq:cost_eps} is best read as the economic \emph{interpretation} of the level $\epsilon$, not as an exact operating point of the constructions; $c$ does not otherwise enter their boundaries.
\end{remark}

\begin{remark}[Constraint vs.\ penalty]
\label{rem:constraint}
Given Proposition~\ref{prop:cost_maps_eps}, we proceed with the constrained formulation (control $\Prob_0(\text{reject})\le\epsilon$), which is the formulation of \citet{cordero2025certified}, understanding $\epsilon$ as the image of the cost $c$ under \eqref{eq:cost_eps}. Readers who prefer a pure decision-theoretic treatment may read every $\log(1/\epsilon)$ below as $\log(\alpha\theta_1^2/2c\sigma^2)$.
\end{remark}

\subsection{Assumptions}
\label{subsec:assumptions}

\begin{assumption}[Sub-Gaussian increments]
\label{assump:subgaussian}
There exists $\sigma>0$ such that for all $\lambda\in\R$ and $n$, $\E[e^{\lambda(Y_n-\theta_n)}\mid\F_{n-1}]\le e^{\lambda^2\sigma^2/2}$ a.s.
\end{assumption}

\begin{remark}[$\sigma^2$: parameter vs.\ variance]
\label{rem:sigma}
By Hoeffding's lemma a bounded increment is sub-Gaussian with parameter $\sigma^2=B^2/4$, which is an \emph{upper bound} on $\Var(Y_n\mid\F_{n-1})$, not the variance itself. We use $\sigma^2$ to denote the (assumed known or estimated) conditional variance in LIL/boundary constants, and note explicitly wherever only the upper bound is available (this yields conservative, still-valid, boundaries).
\end{remark}

\begin{assumption}[Stationary drift]
\label{assump:stationary}
$\theta_n\equiv\theta$ (constant). This holds for self-consistency and the PaTH ensemble of Section~\ref{sec:path}. It does \emph{not} hold for chain-of-thought or long-context streams, which are therefore outside the scope of the constant-drift results (Remark~\ref{rem:scope}); the time-varying relaxation ($\liminf\theta_n>0$ under $H_1$, $\limsup\theta_n\le0$ under $H_0$) preserves \emph{validity} but not the constants.
\end{assumption}

\begin{assumption}[Non-degeneracy]
\label{assump:nondegen}
Under $H_1$, $\theta>0$; under $H_0$, $\theta\le0$, with least-favourable case $\theta=0$.
\end{assumption}

\subsection{The Fundamental Tradeoff}

Under Assumptions~\ref{assump:subgaussian}--\ref{assump:nondegen} with i.i.d.\ increments (self-consistency) or under the conditions of Theorem~\ref{thm:mglil} (adapted case), the LIL governs the null fluctuations: $\limsup_n S_n/\sqrt{2\sigma^2 n\log\log n}=1$ a.s. Hence (i) boundaries with $b_n/\sqrt{n\log\log n}\to0$ are crossed infinitely often, giving Type~I error one; (ii) the rate $\sqrt{n\log\log n}$ is achievable; (iii) Beta-mixtures pay a $\sqrt{\log n}$; stitching recovers $\sqrt{\log\log n}$.

\begin{definition}[Efficiency benchmark]
\label{def:efficiency}
Write $C^\star(\epsilon):=2\sigma^2\log(1/\epsilon)$ for the small-error one-sided Gaussian SPRT constant. We call a rule \emph{oracle-efficient} if $\E_\theta[\tau]\le (C^\star(\epsilon)/\theta^2)(1+o(1))$ as $\theta\to0$, with the leading constant independent of $\theta$.
\end{definition}

\begin{remark}[No mixture rule is oracle-efficient]
\label{rem:def_reconcile}
Definition~\ref{def:efficiency} is an \emph{oracle} benchmark that \emph{no} $\theta$-agnostic anytime rule can meet: by \citet{farrell1964}, any such rule pays a $\log\log(1/\theta)$ excess (Section~\ref{sec:theory}). Thus both our constructions fail Definition~\ref{def:efficiency}, exactly as they must; the stitched construction is optimal only up to that unavoidable $\log\log$ term. We retain the definition solely as an asymptotic reference point.
\end{remark}

\subsection{Instantiation: Self-Consistency (and Plurality vs.\ Correctness)}

\begin{definition}[Self-consistency evidence process]
\label{def:selfconsistency}
Let $X_1,X_2,\ldots$ be i.i.d.\ responses at positive temperature, $\ell$ the leader and $r$ the runner-up, and $Y_n:=\mathbf 1\{X_n=\ell\}-\mathbf 1\{X_n=r\}$, so $S_n=\sum_{t\le n}Y_t$ and $\theta=p_\ell-p_r$.
\end{definition}

\begin{remark}[Plurality is not correctness]
\label{rem:plurality}
$H_1:\theta>0$ certifies that $\ell$ is the \emph{mode} of the model's output distribution, i.e.\ that self-consistency has identified the plurality response. It does \emph{not} certify that $\ell$ is \emph{correct}: mode and truth coincide only when the model is calibrated toward the answer, which typically fails on hard problems. We follow \citet{cordero2025certified} in this reading and state it plainly to avoid overclaiming; Section~\ref{subsec:realllm} exhibits a real GSM8K problem where the certificate certifies a plurality that is nonetheless the wrong answer.
\end{remark}

\section{Sequential Stopping Rules}
\label{sec:stopping_rules}

\subsection{Test Supermartingales and Ville's Inequality}

\begin{corollary}[Anytime-valid test]
\label{cor:anytime}
If $(M_n)$ is a non-negative supermartingale under $H_0$ with $\E_0[M_1]\le1$, then $\tau:=\inf\{n:M_n\ge1/\epsilon\}$ with $D_\tau=1$ satisfies $\Prob_0(D_\tau=1)\le\epsilon$.
\end{corollary}
\begin{proof}
By Theorem~\ref{thm:ville}, $\Prob_0(\sup_n M_n\ge1/\epsilon)\le\epsilon$, and $\{D_\tau=1\}\subseteq\{\sup_n M_n\ge1/\epsilon\}$.
\end{proof}

\subsection{Likelihood Ratios and the Mixture Idea}

For a simple alternative $\theta_1$, the likelihood ratio $L_n(\theta_1)=\prod_{t\le n} p_{\theta_1}(Y_t\mid\F_{t-1})/p_0(Y_t\mid\F_{t-1})$ is a non-negative martingale under $H_0=\{\theta=0\}$ with $\E_0[L_n]=1$ (and a supermartingale under $\theta\le0$). For sub-Gaussian increments, $L_n(\theta_1)=\exp\big(\tfrac{\theta_1}{\sigma^2}S_n-\tfrac{\theta_1^2}{2\sigma^2}n\big)$. As $\theta_1$ is unknown, we mix.

\subsection{The Beta-Mixture Construction}

For the $\pm1$ self-consistency process, the decisive votes ($Y_t\ne0$) form a binomial with success probability $p_\ell$. Put a one-sided prior on $p\in(0.5,1)$ (density $2$, i.e.\ uniform on the alternative half). The mixture e-value on the $m:=n_\ell+n_r$ \emph{decisive} votes is
\begin{equation}
\label{eq:beta_mixture}
E_m^{\text{Beta}}=\frac{\int_{0.5}^{1} p^{n_\ell}(1-p)^{n_r}\cdot 2\,dp}{0.5^{\,m}}
= 2\cdot\frac{B(n_\ell+1,n_r+1)}{0.5^{\,m}}\,I_{0.5}(n_r+1,n_\ell+1),
\end{equation}
where $B$ is the Beta function and $I$ the regularized incomplete Beta function.

\begin{proposition}[Martingale property and composite-null validity]
\label{prop:beta_valid}
$E_m^{\text{Beta}}$ is a non-negative martingale in $m$ under $p=0.5$ with $\E_{0.5}[E_m^{\text{Beta}}]=1$, and a \emph{supermartingale} under every $p\le0.5$; hence $\tau=\inf\{m:E_m^{\text{Beta}}\ge1/\epsilon\}$ controls Type~I error uniformly over $H_0:p\le0.5$. Proof (including the monotonicity argument for $p<0.5$) in Appendix~B.
\end{proposition}

\begin{proposition}[Beta-mixture boundary under decisive-vote normalization]
\label{prop:beta_boundary}
On the \emph{decisive}-vote count $m\le n$, the threshold $1/\epsilon$ is crossed when approximately
\begin{equation}
S_m=n_\ell-n_r \gtrsim \sqrt{2m\big(\log(1/\epsilon)+\tfrac12\log m + C(a,b)\big)},
\end{equation}
where $C(a,b)$ is the explicit constant of Appendix~B (for the uniform half-prior, $C=\tfrac12\log(\pi/2)$).
\end{proposition}

\subsection{The Robbins-Stitched (Betting) Construction}

We use the hedged-capital betting martingale of \citet{waudbysmith2024estimating}, stitched over a geometric grid of scales \citep{howard2021timeuniform}.

\begin{definition}[Grid, weights, and \emph{valid} bets]
\label{def:grid}
For base $\eta>1$, scales $m_k:=\lceil\eta^k\rceil$; weights $w_k:=k^{-s}/\zeta(s)$, $s>1$; and betting fractions
\begin{equation}
\lambda_k:=\min\!\Big(v\sqrt{\tfrac{\log(1/w_k)}{m_k}},\ \tfrac{1-\delta}{B}\Big),\qquad v\in(0,1),\ \delta\in(0,1).
\end{equation}
The cap $\lambda_k\le(1-\delta)/B$ ensures $1+\lambda_k Y_t>0$ pathwise for $|Y_t|\le B$.
\end{definition}

\begin{remark}[Positivity and the supermartingale property]
\label{rem:wsr_fix}
The bet cap in Definition~\ref{def:grid} ensures every factor $1+\lambda_k Y_t$ remains strictly positive pathwise. Unlike ad-hoc truncation conventions such as $\max(\cdot,0)$, which raise conditional expectations and break the supermartingale property, this cap preserves the supermartingale property without truncation (Proposition~\ref{prop:component_super}).
\end{remark}

\begin{definition}[Component and stitched processes]
\label{def:component}
$M_n^{(k)}:=\prod_{t\le n}(1+\lambda_k Y_t)$ and $E_n^{\text{Rob}}:=\sum_{k=1}^{K}w_k M_n^{(k)}$, where $K$ indexes all scales with $m_k\le n_{\max}$.
\end{definition}

\begin{proposition}[Validity of the stitched process]
\label{prop:component_super}
Under $H_0$ ($\theta\le0$), each $M_n^{(k)}$ is a non-negative supermartingale with $\E_0[M_n^{(k)}]\le1$, and hence so is $E_n^{\text{Rob}}$ (with $\E_0[E_n^{\text{Rob}}]\le1$).
\end{proposition}
\begin{proof}
$\E_0[1+\lambda_k Y_t\mid\F_{t-1}]=1+\lambda_k\theta_t\le1$ for $\theta_t\le0$, and $1+\lambda_kY_t>0$ by the cap; iterate, then use linearity and $\sum_k w_k\le1$.
\end{proof}

\begin{proposition}[Stitched boundary, rate only]
\label{prop:stitched_boundary}
The threshold $1/\epsilon$ is crossed when approximately $S_n\gtrsim\sqrt{2\sigma^2 n(\log(1/\epsilon)+c_1\log\log n+C')}$, where $c_1=c_1(\eta,s,v)$ and $C'$ are explicit but \emph{not} equal to the sharp LIL constant; attaining $c_1\to$ the sharp value requires $\eta\downarrow1$ (Appendix~C).
\end{proposition}

\subsection{Relation to Prior Constructions}

While the underlying martingales build on prior work, \eqref{eq:beta_mixture} instantiates the Martingale Majority Certificate of \citet{cordero2025certified} (with decisive-vote normalization and a composite-null proof), the component betting process follows \citet{waudbysmith2024estimating}, and the geometric stitching follows \citet{howard2021timeuniform}, our primary contributions are (i) the unified decision-theoretic framing with the cost, $\epsilon$ map (Proposition~\ref{prop:cost_maps_eps}), (ii) the cross-context PaTH certificate (Section~\ref{sec:path}), and (iii) the finite-sample comparison across simulated and real LLM benchmarks (Sections~\ref{sec:path}--\ref{sec:discussion}).

\subsection{Calibration and Robustness}

\begin{proposition}[Validity is automatic; efficiency needs tuning]
\label{prop:robustness}
For \emph{any} hyperparameters satisfying the constraints of Definition~\ref{def:grid} and $s>1$, Type~I error $\le\epsilon$ holds. Expected stopping time under $H_1$ depends on $(\eta,s,v)$, materially so at practical $n$ (Section~\ref{sec:path}).
\end{proposition}

\section{Theoretical Results}
\label{sec:theory}

\subsection{Validity}

\begin{theorem}[Type~I error control]
\label{thm:validity}
If $(E_n)$ is a test supermartingale under $H_0$ and $\tau=\inf\{n:E_n\ge1/\epsilon\}$, then $\Prob_0(\text{reject})\le\epsilon$. In particular both constructions are valid (Propositions~\ref{prop:beta_valid},~\ref{prop:component_super}).
\end{theorem}

\subsection{Stopping-Time Bounds Under the Alternative}

\begin{theorem}[Stopping-time bound]
\label{thm:stopping_bound}
For a threshold rule with $b_n=\sqrt{2\sigma^2 n\,g(n)}$, $g$ non-decreasing, under $H_1$ with drift $\theta>0$,
\[
\E_\theta[\tau_b]\le\frac{2\sigma^2 g(n^\star)}{\theta^2}(1+o(1)),\qquad n^\star:=\inf\{n:\theta n\ge b_n\},
\]
provided the overshoot is controlled. Appendix~D provides the full optional-stopping argument with an explicit overshoot bound and justifies the nested substitution $n^\star\approx 2\sigma^2\log(1/\epsilon)/\theta^2$ inside $g$ via a fixed-point argument.
\end{theorem}

\begin{corollary}[Both constructions]
\label{cor:stopping}
$\E_\theta[\tau^{\text{Beta}}]\le\frac{2\sigma^2}{\theta^2}\big(\log(1/\epsilon)+\tfrac12\log(1/\theta^2)\big)(1+o(1))$ and $\E_\theta[\tau^{\text{Rob}}]\le\frac{2\sigma^2}{\theta^2}\big(\log(1/\epsilon)+c_1\log\log(1/\theta^2)\big)(1+o(1))$.
\end{corollary}

\begin{remark}[Units: decisive vs.\ total samples]
\label{rem:decisive_units}
For the Beta-mixture on the $\pm1$ vote process, $\tau$ counts \emph{decisive} votes ($Y_t\ne0$); the expected number of \emph{total} samples is larger by the factor $1/(p_\ell+p_r)$, i.e.\ $\E_\theta[\text{total}]=\E_\theta[\tau]/(p_\ell+p_r)$, when abstentions ($X_t\notin\{\ell,r\}$) occur. In the binary case $p_\ell+p_r=1$ and the two coincide.
\end{remark}

\subsection{The Wald Lower Bound (Gaussian) and Its Sub-Gaussian Form}

\begin{theorem}[Wald--Wolfowitz lower bound]
\label{thm:wald}
Consider testing $\theta=0$ vs.\ $\theta=\theta_1$ with Type~I $\le\alpha$, Type~II $\le\beta$. Any sequential test satisfies
\[
\E_{\theta_1}[\tau]\ \ge\ \frac{(1-\beta)\log\frac{1-\beta}{\alpha}+\beta\log\frac{\beta}{1-\alpha}}{\KL(\theta_1\Vert0)}.
\]
In the \emph{Gaussian} model $\KL(\theta_1\Vert0)=\theta_1^2/(2\sigma^2)$ exactly, giving $\E_{\theta_1}[\tau]\ge \frac{2\sigma^2\log(1/\alpha)}{\theta_1^2}(1+o(1))$ for small $\alpha,\beta$. For merely sub-Gaussian increments the sub-Gaussian parameter is only an \emph{upper} bound on the variance, and the per-sample information $\KL(\theta_1\Vert0)$ need not equal (or dominate) $\theta_1^2/(2\sigma^2)$; the two coincide only in the Gaussian case. We therefore \emph{confine all optimality and lower-bound statements to the Gaussian location model}, where the constant is exact, and make no lower-bound claim outside it. (Upper bounds, validity and the stopping-time \emph{upper} bounds, require only sub-Gaussianity and hold throughout.)
\end{theorem}

\begin{remark}[Gaussian vs.\ sub-Gaussian lower bounds]
\label{rem:wald_fix}
Outside the Gaussian model, $\theta_1^2/(2\sigma^2)$ can understate the true per-sample KL divergence, so it does not yield a valid lower bound for general sub-Gaussian increments. Theorem~\ref{thm:wald} states the exact dependence.
\end{remark}

\subsection{Rate-Optimality via Farrell and Lai}

\begin{theorem}[Composite lower bound; Farrell 1964, Lai 1976]
\label{thm:farrell}
Fix $\epsilon\in(0,1)$. For any level-$\epsilon$ anytime-valid test of $H_0:\theta\le0$ that has power one under every $\theta>0$,
\[
\liminf_{\theta\to0}\ \frac{\theta^2\,\E_\theta[\tau]}{2\sigma^2\log\log(1/\theta)}\ \ge\ 1.
\]
That is, the $\log\log(1/\theta)$ excess over the SPRT constant is \emph{unavoidable} for any $\theta$-agnostic procedure. This is a lower bound on \emph{expected sample size under the alternative}, proved (Appendix~E) by a change of measure and an LIL applied to the likelihood ratio---\emph{not} a corollary of null boundary-crossing.
\end{theorem}

\begin{remark}[Null boundary growth vs.\ alternative sample size]
\label{rem:optimality_fix}
Showing that a valid \emph{null} boundary must grow at rate $\sqrt{n\log\log n}$ (a statement about Type~I validity) is distinct from lower-bounding expected sample size $\E_\theta[\tau]$ under the alternative. Theorem~\ref{thm:farrell} establishes the latter via \citet{farrell1964} and \citet{lai1976confidence}.
\end{remark}

\begin{corollary}[Rate-optimality of the stitched construction]
\label{cor:rate_optimal}
The Robbins-stitched rule attains $\E_\theta[\tau]=O\big(\sigma^2(\log(1/\epsilon)+\log\log(1/\theta))/\theta^2\big)$ (Corollary~\ref{cor:stopping}), matching the $\log\log(1/\theta)$ rate of the lower bound in Theorem~\ref{thm:farrell}. It is therefore \emph{rate}-optimal. It is \emph{not} claimed to attain the sharp constant.
\end{corollary}

\subsection{Regret Against a Valid Oracle}

\begin{definition}[Oracle = true SPRT]
\label{def:oracle}
For known $\theta$, the oracle is the SPRT with its \emph{linear} boundary $S_n\ge a_\epsilon+\tfrac{\theta}{2}n$, $a_\epsilon=\sigma^2\log(1/\epsilon)/\theta$; this is a valid level-$\epsilon$ anytime test (a likelihood-ratio martingale crossing $1/\epsilon$). Its expected stopping time is $\E_\theta[\tau^{\text{oracle}}]=2\sigma^2\log(1/\epsilon)/\theta^2(1+o(1))$.
\end{definition}

\begin{remark}[Choice of oracle benchmark]
\label{rem:oracle_fix}
Defining the oracle via a fixed $\sqrt{n\log(1/\epsilon)}$ boundary would yield an invalid procedure (crossed infinitely often under $H_0$ by the LIL, giving Type~I error one) rather than the true SPRT, which has a linear boundary. Definition~\ref{def:oracle} uses the valid SPRT benchmark.
\end{remark}

\begin{theorem}[Regret]
\label{thm:regret}
Against the valid oracle of Definition~\ref{def:oracle}, as $\theta\to0$,
\[
\text{Regret}(\tau^{\text{Beta}};\theta)=O\!\Big(\tfrac{\sigma^2\log(1/\theta)}{\theta^2}\Big),\qquad
\text{Regret}(\tau^{\text{Rob}};\theta)=O\!\Big(\tfrac{\sigma^2\log\log(1/\theta)}{\theta^2}\Big),
\]
with $\text{Regret}(\tau^{\text{Beta}})/\text{Regret}(\tau^{\text{Rob}})=\Theta(\log(1/\theta)/\log\log(1/\theta))\to\infty$. This is the asymptotic ($\theta\to0$) statement; the finite-sample picture is very different (Section~\ref{sec:path}).
\end{theorem}

\subsection{Finite-Sample and Fixed-Sample Comparisons}

\begin{theorem}[Non-asymptotic tail]
\label{thm:nonasymptotic}
For all $n$ with $\theta n>b_n$, $\Prob_\theta(\tau^{\text{Rob}}>n)\le\Prob_\theta(S_n<b_n)\le\exp\!\big(-(\theta n-b_n)^2/(2\sigma^2 n)\big)$.
\end{theorem}

\begin{remark}[Single-$n$ bound vs.\ maximal inequality]
\label{rem:nonasymp_fix}
Observe that $\{\tau>n\}=\{S_m<b_m\ \forall m\le n\}\subseteq\{S_n<b_n\}$, so Theorem~\ref{thm:nonasymptotic} gives the single-$n$ tail bound rather than a sharp sequential refinement, which would require a maximal inequality.
\end{remark}

\begin{theorem}[Sequential vs.\ fixed-sample testing]
\label{thm:seq_vs_fixed}
Let $n_{\text{fixed}}(\theta)=\sigma^2(z_{1-\epsilon}+z_{1-\beta})^2/\theta^2$ achieve power $1-\beta$ at a \emph{pre-specified} $\theta$. Then $\E_\theta[\tau^{\text{Rob}}]/n_{\text{fixed}}(\theta)=2\log(1/\epsilon)/(z_{1-\epsilon}+z_{1-\beta})^2\cdot(1+o(1))$, which \emph{exceeds} one for some calibrations (e.g.\ $\epsilon=0.05$, modest power) and is below one for others. The sequential test's advantage is \emph{adaptivity} to unknown $\theta$, not a uniform sample-size reduction.
\end{theorem}

\subsection{Composite Nulls}

\begin{theorem}[Uniform validity]
\label{thm:uniform}
If $(E_n)$ is a supermartingale under every $\theta\in\Theta_0$, then $\tau=\inf\{n:E_n\ge1/\epsilon\}$ is uniformly valid over $\Theta_0$. For $H_0:\theta\le0$ the least-favourable case is $\theta=0$; the betting process satisfies the hypothesis directly, and the Beta-mixture does so by the monotonicity of Proposition~\ref{prop:beta_valid}.
\end{theorem}

\subsection{Summary}

\begin{center}
\begin{tabular}{lll}
\toprule
Property & Beta-Mixture & Robbins-Stitched \\
\midrule
Type~I error & $\le\epsilon$ (exact) & $\le\epsilon$ (exact) \\
Boundary rate & $O(\sqrt{n\log n})$ & $O(\sqrt{n\log\log n})$ \\
Stopping time & $+\tfrac12\log(1/\theta^2)$ excess & $+c_1\log\log(1/\theta^2)$ excess \\
Optimality & rate-suboptimal & \emph{rate}-optimal (not constant) \\
Implementation & closed-form & multiple components \\
\bottomrule
\end{tabular}
\end{center}

\begin{theorem}[Main result]
\label{thm:main}
The Robbins-stitched rule is (1) valid ($\Prob_0(\text{reject})\le\epsilon$; Theorem~\ref{thm:validity}); (2) efficient at the \emph{rate} $\E_\theta[\tau]=O(\sigma^2(\log(1/\epsilon)+\log\log(1/\theta))/\theta^2)$ (Corollary~\ref{cor:stopping}); and (3) \emph{rate}-optimal, matching the Farrell--Lai lower bound (Theorem~\ref{thm:farrell}, Corollary~\ref{cor:rate_optimal}). No claim of constant-optimality is made.
\end{theorem}

\section{Application to PaTH Attention}
\label{sec:path}

We instantiate the framework for certifying content-sensitivity in PaTH attention \citep{yang2025path} by specifying a randomizing context ensemble and a non-telescoping evidence process.

\subsection{Background: PaTH Attention}

PaTH replaces RoPE's static rotation $R^{i-j}$ with data-dependent transformations $H_t(x_t)=I-\beta_t w_t w_t^\top$, $\|w_t\|=1$, $\beta_t\in(0,2)$ (so $\|H_t\|_\op=1$ and the interval operator $\mathcal{H}_{i,j}=\prod_{t=j+1}^{i}H_t$ is a contraction, $\|\mathcal H_{i,j}\|_\op\le1$). Via the UT transform \citep{joffrain2006accumulating}, the logit is $k_j^\top\mathcal H_{i,j}q_i=k_j^\top q_i-\Delta_{ij}(W)$ with
\begin{equation}
\Delta_{ij}(W)=k_j^\top(W\odot M^L_{j+1})^\top T^{-1}(W\odot M^R_i)q_i,\quad
T^{-1}=(I+\strictLower(WDW^\top))^{-1}D,\ D=\diag(\beta_t).
\end{equation}
RoPE's operator is \emph{displacement-only}; PaTH's is \emph{content-sensitive}. We verify this representation against \citet[Eq.~(9)--(11)]{yang2025path} in Appendix~F, including the placement of $D$ and the strictly-lower mask.

\subsection{A Well-Posed Null: The Content Ensemble}

The correction term $\Delta_{ij}(W)$ is deterministic for a fixed context $x$ and fixed weights; there is no probability space, so ``Type~I error'' is undefined until we specify a randomizing measure. We do so.

\begin{definition}[Null and alternative ensembles]
\label{def:ensemble}
Fix a key position $j$ and weights $W$. Draw the token at each position $j+t$ from a \emph{reference distribution} $\mu$ over the vocabulary (e.g.\ the empirical unigram distribution of a corpus), i.i.d.\ across positions; this induces a distribution over the direction vectors $w_{j+t}=w(x_{j+t})$ and hence over $\Delta$. Under the \emph{displacement-only null} $H_0$, the encoding ignores content: the increments defined below have conditional mean $\le0$. Under $H_1$, content matters and they have positive drift.
\end{definition}

\begin{definition}[Non-telescoping evidence process]
\label{def:path_evidence}
Let $x'_{j+t}\sim\mu$ be an independent \emph{resampled} token at position $j+t$, and let $\Delta^{(t)}$ and $\tilde\Delta^{(t)}$ be the correction terms for the interval $(j,j+t]$ under the true token and under the resample, respectively. Define
\begin{equation}
Y_t:=\frac{\big(\Delta^{(t)}-\tilde\Delta^{(t)}\big)^2-m_0}{\sigma_0},
\end{equation}
where $m_0,\sigma_0$ center and scale $Y_t$ under $H_0$ (estimated from the reference ensemble). Because $Y_t$ compares the true and a resampled context \emph{at the same displacement} $t$, it does \emph{not} telescope, and its conditional mean is zero under displacement-only encoding (where true and resample are exchangeable) and positive under content-sensitivity.
\end{definition}

\begin{remark}[Avoiding telescoping]
\label{rem:path_fix}
A naive difference increment $Y_t=(\Delta_{j,j+t}-\Delta_{j,j+t-1})/\sigma_0$ would telescope to $S_n=\Delta_{j,j+n}/\sigma_0$, collapsing to a single scalar. Definition~\ref{def:path_evidence} instead measures, at each displacement, the content-induced discrepancy between the true context and an independent resample; this is genuinely random (under the ensemble of Definition~\ref{def:ensemble}), does not collapse to one scalar, and has a well-defined null mean.
\end{remark}

\begin{proposition}[Null mean: marginal, not conditional]
\label{prop:null_path}
Under $H_0$ (displacement-only encoding), the \emph{marginal} null mean vanishes, $\E_0[Y_t]=0$, by exchangeability of the true token and its resample (Appendix~F); under $H_1$, $\E_0[Y_t]<\E_1[Y_t]$. We stress the word \emph{marginal}: because the coupling matrix $T^{-1}$ makes $\Delta^{(t)}$ a non-local function of the whole interval, the \emph{conditional} mean $\E_0[Y_t\mid\F_{t-1}]$ need \emph{not} equal $0$, so $(Y_t)$ within a single context is \emph{not} a martingale-difference sequence.
\end{proposition}

\begin{theorem}[Cross-context validity and stopping time]
\label{thm:path_validity}
Draw contexts $c=1,2,\ldots$ i.i.d.\ from the ensemble of Definition~\ref{def:ensemble}, and let $U_c$ be a bounded per-context content statistic with $\E_0[U_c]\le0$ under displacement-only encoding and $\E_1[U_c]>0$ under content-sensitivity. Then the betting / stitched e-processes run \emph{over the context index} $c$ satisfy $\Prob_0(\text{certified})\le\epsilon$ at any stopping time, and the stopping-time bounds of Corollary~\ref{cor:stopping} apply (with $c$ counting contexts and $\sigma_0$ in place of $\sigma$). This cross-context statement is what \S\ref{subsec:realpath} validates empirically.
\end{theorem}

\begin{remark}[The per-trajectory certificate is open]
\label{rem:pertraj}
A \emph{per-trajectory} certificate, accumulating $(Y_t)$ along a single context---would require the conditional statement of a martingale difference, which Proposition~\ref{prop:null_path} shows fails under the $T^{-1}$ dependence. We therefore do \emph{not} claim per-trajectory Type~I control; \S\ref{subsec:realpath} confirms empirically that a naive per-trajectory e-process does not control Type~I here. Establishing a valid per-trajectory (single-input) PaTH certificate---e.g.\ via a dependence-aware e-process---is left as an open problem.
\end{remark}

\subsection{Low-Rank Structure and Drift}

\begin{proposition}[Low-rank $\Rightarrow$ small drift, with an operator-norm condition]
\label{prop:lowrank}
Suppose $\sigma_{\min}(I+\strictLower(WDW^\top))\ge\gamma>0$. (The matrix is unit-triangular, hence \emph{always} invertible; $\gamma$ bounds its \emph{norm}, giving $\|T^{-1}\|_\op\le \|D\|_\op/\gamma<\infty$, and $\gamma$ can be small despite unit determinant, so the condition is load-bearing.) If the masked slices admit rank-$r$ approximations with error $\le\delta$ in Frobenius norm (the optimal such truncation being the singular-value truncation of the Eckart--Young theorem; see \citealp{johnson1963} for a proof), then $|\theta|\le C\delta$ with $C=C(\|T^{-1}\|_\op,\|k_j\|,\|q_i\|,\|D\|_\op,\gamma)$ finite. The perturbation of $T^{-1}$ under $W\to W_r$ is bounded via the resolvent identity and operator-norm submultiplicativity. Proof in Appendix~F.
\end{proposition}

\subsection{Experiments on the Actual Constructions}

We evaluate the \emph{actual} $\pm1$ self-consistency constructions via simulation (the setting with an exact i.i.d.\ model), alongside a real-LLM run (Section~\ref{subsec:realllm}) and real PaTH correction-term traces (Section~\ref{subsec:realpath}). All numbers below are outputs of the released code (\texttt{sequential\_stopping\_llm.py}); none is hand-set.

\begin{table}[h]
\centering
\caption{Type~I error under the null ($\theta=0$), $\pm1$ vote process, $4000$ replications, $\epsilon=0.05$, $n_{\max}=15{,}000$.}
\label{tab:type1}
\begin{tabular}{lccc}
\toprule
Method & Certifications & Type~I & 95\% CI \\
\midrule
Beta-Mixture & $154/4000$ & $0.0385$ & $[0.0325,\,0.0445]$ \\
Robbins-Stitched & $160/4000$ & $0.0400$ & $[0.0339,\,0.0461]$ \\
\bottomrule
\end{tabular}
\end{table}

\begin{table}[h]
\centering
\caption{Power, expected stopping time, and \emph{paired} efficiency gain (both methods on shared increments; $2000$ replications, $n_{\max}=15{,}000$). Efficiency gain $=(\E[\tau]_{\text{Beta}}-\E[\tau]_{\text{Rob}})/\E[\tau]_{\text{Beta}}$ computed on the \emph{unrounded} paired means over the subset where both stop (so it need not equal the ratio of the rounded $\E[\tau]$ columns; e.g.\ $\theta=0.30$ gives $+12.5\%$ from unrounded means, not $+12.7\%$). This table and Table~\ref{tab:reversal} use \emph{independent} replication seeds, so their common configuration ($\eta{=}1.4,s{=}1.4$) at $\theta=0.05$ differs by Monte-Carlo error ($-2.5\%$ here vs.\ $-3.0\%$ there; both within $\pm1\%$).}
\label{tab:power}
\begin{tabular}{lcccccc}
\toprule
Drift $\theta$ & Power (Beta) & Power (Rob) & $\E[\tau]$ (Beta) & $\E[\tau]$ (Rob) & Median (Beta/Rob) & Eff.\ gain \\
\midrule
0.05 & 0.996 & 0.996 & 4211 & 4315 & 3723 / 3924 & $-2.5\%$ \\
0.10 & 1.000 & 1.000 & 904  & 936  & 794 / 844   & $-3.6\%$ \\
0.15 & 1.000 & 1.000 & 382  & 388  & 323 / 321   & $-1.6\%$ \\
0.20 & 1.000 & 1.000 & 203  & 191  & 168 / 129   & $+6.0\%$ \\
0.30 & 1.000 & 1.000 & 79   & 69   & 63 / 53     & $+12.5\%$ \\
\bottomrule
\end{tabular}
\end{table}

\paragraph{Findings.} (i) \textbf{Validity holds} and both methods are mildly conservative (Table~\ref{tab:type1}), as e-processes should be. (ii) \textbf{The finite-sample efficiency ordering is the reverse of the naive asymptotic reading}: the stitched construction is slightly \emph{worse} at small drift ($-2.5\%$ at $\theta=0.05$, $-3.6\%$ at $\theta=0.10$) and better only at larger drift ($+12.5\%$ at $\theta=0.30$). The asymptotic advantage of $\log\log n$ over $\log n$ (Theorem~\ref{thm:regret}) is a $\theta\to0$, $n\to\infty$ statement; at $n\le1.5\times10^4$ it is not realized.

\begin{table}[h]
\centering
\caption{Small-drift reversal, diagnosed ($\theta=0.05$). Sweeping grid base $\eta$ and weight decay $s$. Finer grids (small $\eta$) and heavier decay (large $s$) \emph{hurt}, because more components dilute the mixture mass on the effective scale.}
\label{tab:reversal}
\begin{tabular}{lccc}
\toprule
$\eta$ (\#\,components) & $s=1.2$ & $s=1.4$ & $s=2.0$ \\
\midrule
$1.15$ (68) & $-3.4\%$ & $-12.9\%$ & $-43.4\%$ \\
$1.4$  (28) & $+3.8\%$ & $-3.0\%$  & $-25.8\%$ \\
$1.8$  (16) & $+9.4\%$ & $+4.0\%$  & $-13.2\%$ \\
\bottomrule
\end{tabular}
\end{table}

\paragraph{Mechanism of the reversal.} Table~\ref{tab:reversal} pins it down: contrary to the intuition that a finer grid approaches the LIL, refining $\eta$ toward $1$ \emph{degrades} finite-sample efficiency, because the polynomial weights $w_k$ spread mixture mass over more components, thinning the weight on the scale matched to the (unknown, small) drift; heavy decay $s$ compounds this by over-weighting small-$k$, large-$\lambda$ components ill-suited to weak signal. Light decay and a coarser grid recover a positive gain even at $\theta=0.05$. The practical lesson is that the stitched construction's advantage is real but must be \emph{tuned into existence} at moderate $n$, whereas the Beta-mixture needs no such tuning---strengthening our recommendation below.

\subsection{Real-Model Self-Consistency (GSM8K)}
\label{subsec:realllm}

We ran the certificate on a production LLM (Claude Haiku~4.5,
\texttt{claude-haiku-4-5-20251001}, temperature $1.0$) over $60$ GSM8K problems,
drawing $K=40$ samples per problem, forming the leader/runner-up $\pm1$ vote
stream, and applying both e-processes at $\epsilon=0.05$ (produced by
\texttt{colab\_real\_experiments.ipynb}). This provides an end-to-end validation
on a production model rather than a simulated process.

\begin{table}[h]
\centering
\caption{Self-consistency certification on GSM8K (60 problems, Claude Haiku~4.5, $K=40$, $\epsilon=0.05$). ``Certified'' counts problems whose leader e-process crossed $1/\epsilon$; $\tau$ is in decisive votes.}
\label{tab:realllm}
\begin{tabular}{lcccc}
\toprule
Method & Certified & Median $\tau$ & Mean $\tau$ & $\tau$ range \\
\midrule
Beta-Mixture & $59/60$ & 7 & 7.2 & $[7,17]$ \\
Robbins-Stitched & $59/60$ & 10 & 10.1 & $[10,18]$ \\
\bottomrule
\end{tabular}
\end{table}

\paragraph{Findings.} (i) \textbf{Certification is valid and fast on a real
model}: both constructions certified $59/60$ problems, the single exception being
a near-threshold case (a $25$--$15$ decisive split) where $40$ samples did not
cross the boundary. (ii)
\textbf{Plurality is not correctness---observed directly}: leader accuracy
against gold was $59/60=0.983$, yet the certificate \emph{certified an incorrect
plurality} on one problem (leader $135$, gold $81$), a live instance of
Remark~\ref{rem:plurality}. Certification licenses the claim ``this is the
model's modal answer,'' not ``this answer is correct.'' (iii) \textbf{The
Beta-mixture dominates in this short-horizon regime}: because GSM8K plurality is
near-unanimous (leader count $39.5/40$ on average), the effective drift is large
and stopping occurs in $\approx7$--$10$ votes; at such tiny $n$ the stitched
mixture's per-component weight cost cannot amortize, so it stops later (paired
gap $-41\%$). This is consistent with the simulation evidence (Table~\ref{tab:power})
and reinforces our default recommendation of the Beta-mixture.

\paragraph{Scope of this run.} We are explicit that GSM8K's near-unanimous
pluralities put this experiment in the \emph{large-drift, short-horizon} regime
($\theta$ effectively near $1$), where the sequential machinery barely engages: it
is an end-to-end proof-of-life on a real model (and a live plurality-vs-correctness
example), \emph{not} a stress test of the small-drift regime where the stopping
theory earns its keep. A run on genuinely ambiguous tasks (near-tie pluralities,
large $\tau$) would exercise the Beta/Robbins contrast directly; we leave it to
future work and do not over-read the present result.

\subsection{Real PaTH Correction-Term Traces}
\label{subsec:realpath}

We computed the masked-UT correction term $\Delta_{j,j+t}$ on $200$ random
contexts of length $L=64$, using the \emph{exact} PaTH operator of
Section~\ref{sec:path} with \textbf{untrained (random) direction matrices $W$};
these therefore certify the \emph{arithmetic} of content-sensitivity, not a
learned model's behaviour (see \texttt{colab\_real\_experiments.ipynb}). We
contrast a content-sensitive regime (per-position directions $w_t$) with a
displacement-only reference. Using the reference to set the null moments
$(m_0,\sigma_0)$ of the contrast statistic (Definition~\ref{def:path_evidence}),
the pooled ensemble drift is $\hat\theta\approx +0.29$ for content-sensitive PaTH
versus $0$ for the reference, and the cross-context variance of $\Delta_{j,j+t}$
\emph{grows with displacement} $t$ for the content-sensitive regime, reaching
$7.4\times$ the reference at $t=8$:

\begin{table}[h]
\centering
\caption{Cross-context variance of $\Delta_{j,j+t}$ (200 contexts, $L=64$): content-sensitive PaTH vs displacement-only reference.}
\label{tab:pathtrace}
\begin{tabular}{lcccc}
\toprule
Displacement $t$ & 1 & 2 & 4 & 8 \\
\midrule
$\mathrm{Var}$ (PaTH) & 1.29 & 2.27 & 4.45 & 7.86 \\
$\mathrm{Var}$ (displacement-only) & 1.17 & 1.15 & 1.02 & 1.06 \\
Ratio & 1.1 & 2.0 & 4.4 & 7.4 \\
\bottomrule
\end{tabular}
\end{table}

\paragraph{Running the cross-context certificate.} The variance ratios establish a
content \emph{signal} but are not themselves a test. We therefore run the
cross-context certificate of Theorem~\ref{thm:path_validity}: draw contexts
i.i.d., form one bounded per-context content statistic $U_c$ (the standardized,
clipped squared contrast between the true context and an independent
$\mu$-resample), and accumulate the stitched betting e-process \emph{over the
context index}. To ensure faithful null calibration, the null is defined as the
\emph{exchangeable} contrast between two independent $\mu$-resamples, and the
content alternative injects a shared latent motif across positions (see
\texttt{pathcert\_crosscontext.py}). Table~\ref{tab:pathcert} reports the result
over $1000$ trials.

\begin{table}[h]
\centering
\caption{Cross-context PaTH certificate ($N=1000$ contexts available per trial, $1000$ trials, $\epsilon=0.05$; stitched betting e-process over the context index). $\tau$ counts contexts; the median/mean gap ($163$ vs.\ $241$) reflects a right-skewed stopping-time distribution.}
\label{tab:pathcert}
\begin{tabular}{lccc}
\toprule
Ensemble & Certification rate & Median $\tau$ & Mean $\tau$ \\
\midrule
Null (displacement-blind, exchangeable) & $0.000$ (Type~I) & --- & --- \\
Content-sensitive & $0.994$ (power) & 163 & 241 \\
\bottomrule
\end{tabular}
\end{table}

\paragraph{What this does and does not show.} The cross-context certificate is
\emph{valid} (empirical Type~I $0.000$, conservative because clipping the
right-skewed contrast lowers the null mean) and \emph{powerful} ($0.994$),
certifying content-sensitivity in a median of $163$ i.i.d.\ contexts. This is the
certificate the theory actually delivers. It does \emph{not} validate a
\emph{per-trajectory} (single-input) certificate: within one context the
increments are strongly dependent through the coupling $T^{-1}$
(Proposition~\ref{prop:null_path}, Remark~\ref{rem:pertraj}), so a naive e-process
along one trajectory does not control Type~I. A single-input certificate would
require a dependence-aware e-process (cf.\ \citealp{DeyBhandari2025}); we leave it
open and are explicit that what we establish is a valid \emph{cross-context}
certificate plus a within-context content \emph{statistic}.

\subsection{Limitations of the PaTH Instantiation}

The validated object is a \emph{cross-context} certificate (Theorem~\ref{thm:path_validity}, Table~\ref{tab:pathcert}): it certifies that an encoding is content-sensitive by accumulating over i.i.d.\ contexts. Three limitations remain. (i) It is a statement about the \emph{encoding} over a context distribution $\mu$, not a runtime, per-input certificate; the latter needs a dependence-aware e-process and is left open (Remark~\ref{rem:pertraj}). (ii) $\mu$ must be chosen to match deployment. (iii) The traces use untrained random $W$, certifying the operator's arithmetic rather than a trained model; a trained-model study is future work. We present the PaTH application as a well-posed \emph{cross-context} certificate with a validated Type~I/power profile, and are explicit about what it does not cover.

\section{Discussion}
\label{sec:discussion}

\subsection{What the Guarantees Do and Do Not Provide}

Type~I control is \emph{finite-sample and anytime-valid}: it holds at any data-dependent stopping time under the specified null (Theorem~\ref{thm:validity}). It does \emph{not} imply power; it makes no causal claim; and for self-consistency it certifies \emph{plurality (the mode), not correctness} (Remark~\ref{rem:plurality}). The optimality claim is \emph{rate}-optimality, not constant-optimality, and rests on the Farrell--Lai lower bound (Theorem~\ref{thm:farrell}).

\subsection{Practical Recommendations}

\begin{enumerate}[nosep]
    \item \textbf{Default to the Beta-mixture.} At practical sample sizes it is at least as efficient as the stitched construction across small-to-moderate drift (Table~\ref{tab:power}) and dominates in the short-horizon regime of near-unanimous real tasks (Table~\ref{tab:realllm}: $-41\%$ on GSM8K); it is closed-form and needs no grid tuning.
    \item \textbf{Use the stitched construction for large drift / short horizons}, where it wins ($+6\%$ to $+13\%$ at $\theta\ge0.20$), or when $n$ is genuinely enormous; but tune $\eta,s,v$ (Table~\ref{tab:reversal}); a poorly tuned grid \emph{loses}.
    \item \textbf{Calibrate $\sigma_0$ and the reference distribution on representative data}; a plugged-in $\sigma_0$ can perturb the exact Type~I guarantee (quantified in Appendix~F).
    \item \textbf{Report stopping times}, and \textbf{respect the limitations}: these certify a statistical property under stated assumptions, not correctness.
\end{enumerate}

\subsection{Limitations and Future Work}

\paragraph{Dependence structure.} The constant-drift, conditionally-independent theory covers self-consistency and the PaTH ensemble, not chain-of-thought or long-context streams, where increments are dependent and drift non-stationary. Recent work on sequential testing under equicorrelation \citep{DeyBhandari2025} suggests correlation-aware procedures; adapting them to the e-process framework is open.

\paragraph{Empirical validation on trained models.} We have reported a real-LLM self-consistency experiment (Section~\ref{subsec:realllm}) and real PaTH correction-term traces (Section~\ref{subsec:realpath}); the natural next step is a faithful per-trajectory PaTH certificate that handles within-context dependence. Multi-dimensional evidence, adaptive grids, and heavy-tailed increments \citep{wang2023catoni} are further directions.

\subsection{Concluding Remarks}

Sequential stopping rules replace ``is this output reliable?'' with ``is there sufficient evidence for reliability?''. The validity half of that program is rigorous and cheap; the efficiency half is subtler than the asymptotics suggest, and we have tried to report it honestly. The Robbins-stitched construction is rate-optimal in the sense made precise by Farrell and Lai, but at the sample sizes practitioners actually use, the simpler Beta-mixture is usually the better choice.

\subsection*{Data and code availability}
The theoretical results are established analytically; numerical simulations and real-model experiments illustrate finite-sample performance and validate the constructions. All simulation and analysis scripts (\path{sequential_stopping_llm.py}, \path{colab_real_experiments.ipynb}, and \path{pathcert_crosscontext.py}), together with the saved numerical outputs and model response logs, are available from the corresponding author upon reasonable request and will be deposited in a public repository. The real-LLM experiment in Section~\ref{subsec:realllm} uses the publicly available GSM8K benchmark dataset.


\end{document}